\documentclass[10pt,letterpaper,journal]{IEEEtran}
\usepackage[hyphens]{url}
\usepackage{graphicx}
\usepackage{cite}
\usepackage{amsmath}
\usepackage{booktabs}
\usepackage{multirow}
\usepackage{placeins}

\title{TS-Encoder: Target-Speaker-Aware Speech Encoding for Speech LLMs in Overlapping Speech}
\author{Duojia~Li, Shuai~Wang, Ke~Zhang, Qingyang~Hong, Lin~Li, and Haizhou~Li%
\thanks{\textit{Corresponding authors: Haizhou Li and Lin Li.}}%
\thanks{Duojia Li and Lin Li are with the School of Electronic Science and Engineering, Xiamen University, Xiamen 361100, China (e-mail: \mbox{lilin@xmu.edu.cn}).}%
\thanks{Shuai Wang is with the School of Intelligence Science and Technology, Nanjing University, Suzhou 215163, China.}%
\thanks{Ke Zhang is with the School of Data Science, The Chinese University of Hong Kong, Shenzhen, Shenzhen 518172, China.}%
\thanks{Qingyang Hong is with the School of Informatics, Xiamen University, Xiamen 361005, China.}%
\thanks{Haizhou Li is with the School of Artificial Intelligence, The Chinese University of Hong Kong, Shenzhen, Shenzhen 518172, China (e-mail: \mbox{haizhouli@cuhk.edu.cn}).}%
\thanks{Duojia Li, Shuai Wang, and Haizhou Li are also with the Shenzhen Loop Area Institute, Shenzhen 518048, China.}}

\begin{document}
\maketitle

\begin{abstract}
Speech large language models (Speech LLMs) may learn to overcome acoustic noise. However, when multiple speakers speak at the same time, the models face a different challenge because each voice in the crosstalk carries valid linguistic content. In such a case, the models are expected to attend to only one voice, just as humans do. Existing techniques typically reconstruct the target waveform before speech encoding, potentially introducing artifacts and losing useful information. We argue that target-speaker selection should instead occur during speech encoding. We propose a target-speaker-aware speech encoder (TS-Encoder). A reference utterance identifies the target speaker, and gated conditioning guides the encoder to represent that speaker's words directly from the mixture without waveform reconstruction. By aligning mixture hidden states with clean-target states from the original encoder, TS-Encoder learns target representations for the existing frozen language backend. On Libri2Mix, TS-Encoder achieves 10.67\% target-speaker word error rate (WER), compared with 12.53\% for a waveform-extraction cascade, while largely retaining the base model's single-speaker performance. It also improves exact match from 60.60\% to 70.08\% on target-aware spoken question answering. On REAL-T English, it generalizes to real meeting and dinner recordings, outperforming the compared extraction cascades and target-speaker recognition systems. These results establish representation-level target focusing as an effective interface for target-aware Speech LLMs.
\end{abstract}


\section{Introduction}
Speech large language models (Speech LLMs) are moving beyond clean transcription toward direct spoken-language interaction \cite{zhang2023speechgpt,chu2023qwenaudio}. In meetings and shared voice interfaces, however, multiple speakers often overlap, and a useful transcript or answer depends on determining whose words are relevant. Unlike background noise, each overlapping voice carries valid linguistic content, although only one should drive the response. A reference utterance specifies that speaker through acoustic identity, while a task instruction requests either the referenced speaker's transcript (target-speaker automatic speech recognition, ASR) or an answer based on that speaker's content (target-aware spoken question answering). Both tasks require associating reference identity with the corresponding linguistic stream in the mixture.

Existing approaches mainly address speaker selection through reference prompting, target-speech extraction, or reference-conditioned recognition. Reference prompting leaves selection implicit: a prepended reference exposes the target voice through the original Speech LLM interface but does not explicitly associate it with matching mixture content. Extraction instead recovers target speech before the Speech LLM. Classical target-speaker extraction (TSE) estimates masks or waveforms \cite{wang2019voicefilter,zmolikova2019speakerbeam}, whereas language-model-based TSE predicts discrete units \cite{tang2026tselm} or codec representations \cite{tang2025lauratse} before synthesis. Downstream transcription or answering then depends on what this separately optimized extractor retains; artifacts and mismatched signal-level and recognition objectives can degrade ASR \cite{higuchi2016frontend,sato2021separate}. Signal recovery and task utility are therefore related but not identical. Learned target-speaker ASR conditions recognition directly on reference identity \cite{moriya2022streaming,moriya2023kd,guo2025sqwhisper}, and representation-level methods extend this control to hidden states \cite{lin2024selectivehubert}. For Speech LLMs, the question is how such target-selective speech representations can support downstream language tasks.

Bridging this gap is nontrivial because the reference carries acoustic identity, whereas downstream language tasks depend on linguistic content. Identity cues therefore need to remain effective as representations evolve from local acoustics toward increasingly language-relevant content. Early processing should distinguish the target voice; later states should preserve target words for transcription and answering while suppressing competing content. These states must also remain usable by the pretrained language backend without retraining it for target-speaker tasks. Conditioning should preserve standard ASR on non-overlapped speech, where speaker selection is unnecessary.

\begin{figure*}[t]
\centering
\includegraphics[width=.95\textwidth]{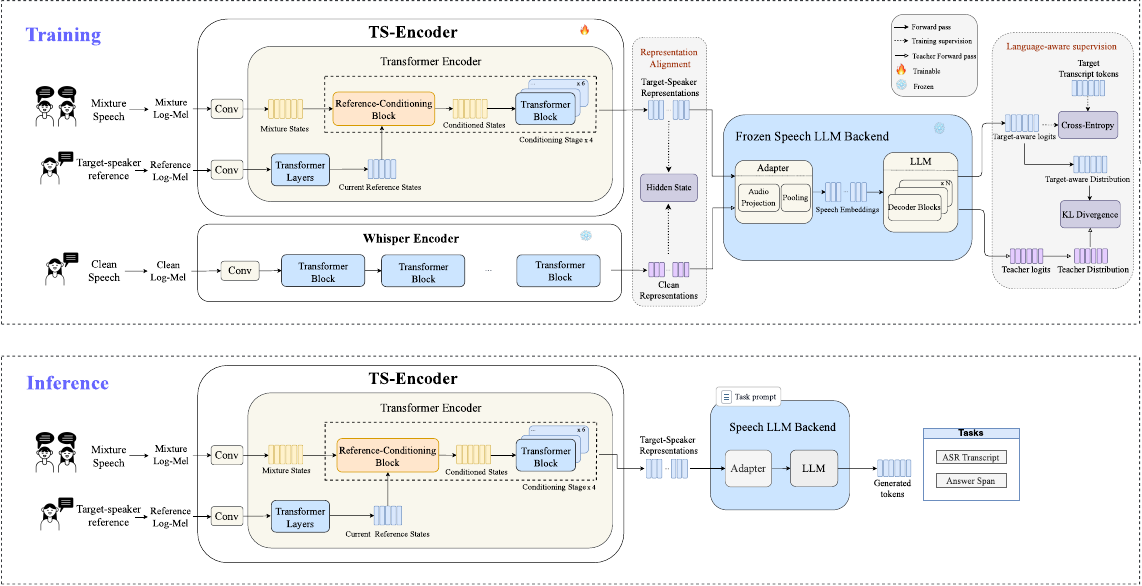}
\par
{\small\textbf{(a)} TS-Encoder training and inference paths. The target-speech teacher path provides training-only supervision; inference uses mixture and reference audio together with a task prompt.\par}
\includegraphics[width=.75\textwidth]{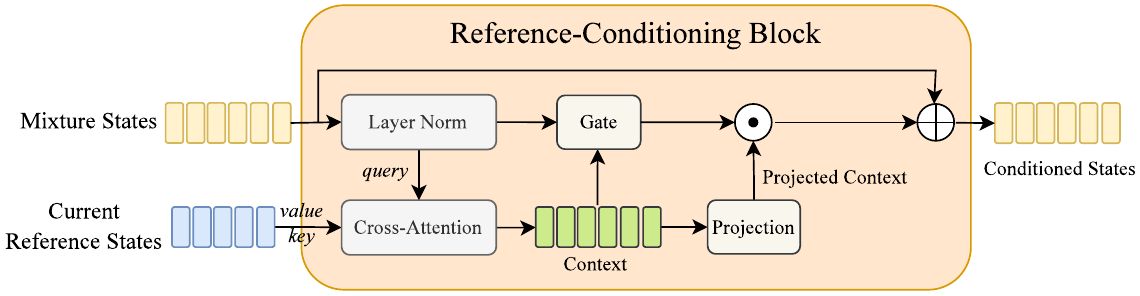}
\par
{\small\textbf{(b)} Gated residual cross-attention for reference conditioning, applied at the front end and after L6, L12, and L18.\par}
\caption{Overview of TS-Encoder and its reference-conditioning mechanism.}
\label{fig:method-overview}
\end{figure*}

Our key insight is that the speaker identity conveyed by the reference should guide mixture encoding so that target-speaker representations are formed before language modeling. We implement this idea in a target-speaker-aware speech encoder (TS-Encoder) that applies gated reference conditioning at multiple depths. During training, it aligns selected mixture states with the original encoder's representations of the same target utterance without competing speech. This guides target recovery in the representation space already used by the frozen language backend. Training subsequently includes non-overlapped speech to maintain standard ASR. The resulting representations support downstream language tasks through the same backend, without first reconstructing a target waveform. Figure~\ref{fig:method-overview} summarizes the training and inference paths.

Evaluation should test both speaker selection and whether selected content remains useful downstream. Transcription measures target-word recovery but cannot establish downstream understanding alone. On Libri2Mix, switching the reference with a fixed mixture tests whether identity controls target selection; single-speaker ASR checks recognition without competing speech. REAL-T \cite{li2025realt} extends evaluation to real meeting and dinner recordings with natural overlap, noise, and reverberation. Target-Aware Spoken Question Answering (TA-SQA) tests whether the resulting representations support answering \cite{lee2018spokensquad,shon2023sluephase2}. Evaluating the same encoder without question-answering training tests transfer beyond target-speaker recognition.

In this paper, we study a novel framework that incorporates auditory attention into speech understanding with language models, and make three contributions:
\begin{itemize}
\item We formulate target-speaker-aware speech encoding as linking the voice in a reference utterance to that speaker's words in the mixture before language modeling.
\item We develop TS-Encoder, which combines gated reference conditioning with clean-target representation alignment and language supervision, and uses single-speaker training to preserve standard ASR.
\item We introduce TA-SQA and a controlled evaluation framework that connects reference-dependent speaker selection to target transcription and direct spoken understanding.
\end{itemize}

\section{Related Work}

Following a reference-specified speaker connects three research lines: Speech LLMs, target-speaker extraction and recognition, and spoken question answering. These directions respectively address speech-to-language modeling, reference-guided processing under overlap, and downstream understanding from speech.

\subsection{Speech LLMs}
Speech LLMs connect acoustic inputs with language models through discrete speech units or continuous speech encoders and adapters \cite{zhang2023speechgpt,rubenstein2023audiopalm,chu2023qwenaudio,tang2024salmonn}. They extend ASR to instruction following, spoken question answering (QA), audio understanding, and dialogue \cite{cui2026minicpmo45}. These tasks depend on speech representations that the language backend can interpret.

\subsection{Target-Speaker Extraction and Recognition}
Target-speaker extraction and ASR use a reference utterance to specify whose mixture content to process. Extraction methods estimate masks or reconstruct waveforms, providing an interpretable downstream input \cite{wang2019voicefilter,zmolikova2019speakerbeam,wang2024wesep}. USEF-TSE uses cross-attention to obtain frame-level target-speaker features without a separate speaker recognition model \cite{zeng2025useftse}. Target-speaker ASR conditions transcript prediction directly and can use knowledge distillation from a clean-speech teacher \cite{moriya2022streaming,moriya2023kd}.

Recent methods adapt speech foundation models for target recognition through learned speaker-conditioned prompts and queries in Whisper \cite{ma2024ptwhisper,guo2025sqwhisper} or reference-conditioned WavLM features in Persona-ASR \cite{meiramov2026personaasr}. Whisper-Sidecar separates mixed embeddings and selects the target stream within frozen Whisper \cite{meng2024whispersidecar}, while Selective HuBERT learns target-conditioned self-supervised representations used with trained downstream models \cite{lin2024selectivehubert}. While Kim and Kim~\cite{kim2026targetspeaker} develop a speaker-aware speech encoder for LLM-based target-speaker ASR, our goal is to equip existing Speech LLMs with the ability to understand a designated speaker in overlapping speech. By adapting only the speech encoder, TS-Encoder enables speaker selection learned through transcription to transfer to downstream language understanding without task-specific adaptation.

\subsection{Spoken Question Answering}
Spoken QA derives answers from speech. The Stanford Question Answering Dataset (SQuAD) established answer-span QA, while Spoken SQuAD studied how ASR errors affect listening comprehension \cite{rajpurkar2016squad,lee2018spokensquad}. The Spoken Language Understanding Evaluation (SLUE) Phase-2 benchmark covers QA, summarization, and inference over longer speech; AudioBench evaluates Audio LLMs across speech QA and broader audio tasks \cite{shon2023sluephase2,wang2025audiobench}. These benchmarks evaluate understanding of speech content; TA-SQA additionally uses a separate speaker reference to specify which concurrent linguistic stream should supply the answer.

\section{Method}
TS-Encoder learns to recover a reference-specified speaker's content as representations for a frozen language backend. Reference conditioning guides mixture encoding, and the original model's clean-target representations provide the learning target. Figure~\ref{fig:method-overview} summarizes the model and its training and inference paths.

\subsection{Problem Formulation}
Let \(x_{\mathrm{tar}}\) denote the target speech component and \(x_{\mathrm{int}}\) the competing speech component. Their mixture is
\begin{equation}
x_{\mathrm{mix}}=x_{\mathrm{tar}}+x_{\mathrm{int}}.
\end{equation}
The reference \(r\) is an independent utterance from the target speaker. We use its audio as an identity cue; its transcript is not an input. Given \(x_{\mathrm{mix}}\) and \(r\), TS-Encoder \(H_\theta\), with trainable parameters \(\theta\), produces
\begin{equation}
Z_{\mathrm{tar}}=H_\theta(x_{\mathrm{mix}},r),
\end{equation}
where \(Z_{\mathrm{tar}}\) is the target-speaker representation sequence supplied to the language backend. A task instruction \(q\) requests either the target transcript (\(q_{\mathrm{asr}}\)) or an answer using a written passage or question (\(q_{\mathrm{qa}}\)). During training, \(x_{\mathrm{tar}}\) provides paired clean-target supervision.

\subsection{TS-Encoder Overview}
The original Speech LLM contains an audio encoder \(E_0\), a projection/pooling module \(P_0\) that maps encoder states into the language input space, and a language backend \(B_0\). TS-Encoder \(H_\theta\) adds reference-conditioning blocks to a copy of \(E_0\). The copied encoder and its conditioning blocks are trained jointly; the original \(E_0\), \(P_0\), and \(B_0\) remain frozen.

During training, \(H_\theta\) processes the mixture and reference, while \(E_0\) encodes the clean target to provide teacher states. Aligning with these states teaches the student to recover target content in the representation space already used by the frozen backend. Both paths use the same \(P_0\) and \(B_0\); the clean-target path also supplies teacher token distributions. Language-loss gradients pass through the frozen backend to update \(H_\theta\).

\subsection{Reference-Conditioned Encoding}
The mixture and reference share the trainable convolutional front end and Transformer weights. The reference is encoded without conditional updates, retaining a sequence of frame-level features. At each conditioning point, mixture states query reference features from the same depth through cross-attention. The mixture carries the content to be recognized, while the reference guides which speaker's content the encoder learns to retain.

Conditioning follows the front end and blocks L6, L12, and L18; each conditioning block has its own parameters. These labels use zero-based block indices and correspond to the seventh, thirteenth, and nineteenth Transformer blocks. The reference path ends at L18, the deepest conditioning point, while the mixture traverses all 24 blocks. Front-end conditioning introduces the target cue before Transformer processing; subsequent updates let the model revisit that cue as the mixture representation evolves.

Let \(h\) and \(M_r\) denote mixture and reference states of shapes \(T_m\times D\) and \(T_r\times D\), with \(T_m\) and \(T_r\) frames and feature dimension \(D\). We apply layer normalization (LN) to the mixture queries before multi-head attention (MHA) over reference keys and values:
\begin{subequations}\label{eq:reference-conditioning}
\begin{equation}
\bar{h} = \mathrm{LN}(h).
\end{equation}
\begin{equation}
c = \mathrm{MHA}(\bar{h},M_r,M_r).
\end{equation}
Reference padding is excluded from attention. For each frame \(t\), we treat \(h_t,\bar{h}_t,c_t\) as \(D\)-dimensional column vectors. A sigmoid gate uses the mixture state and retrieved context to control the update in each feature dimension:
\begin{equation}
g_t = \sigma\!\left(W_g[\bar{h}_t;c_t]+b_g\right),
\quad t=1,\ldots,T_m .
\end{equation}
The context is projected back into the mixture feature space and added as a gated residual:
\begin{equation}
h_t^{+} = h_t + g_t \odot (W_o c_t) .
\end{equation}
\end{subequations}
Here \([\,;\,]\) denotes concatenation, \(\sigma\) is the sigmoid, and \(\odot\) is elementwise multiplication. Trainable \(W_g\), \(b_g\), and \(W_o\) have shapes \(D\times 2D\), \(D\), and \(D\times D\). The projection determines the reference-derived update, while the gate scales it according to the current mixture and context. We initialize \(W_g\) and \(W_o\) to zero and \(b_g=-2\); the zero output projection initially leaves the pretrained mixture representation unchanged.

\subsection{Training Objectives}
Hidden-state alignment supervises the speech representations, while transcript cross-entropy and output distillation supervise text predictions through the frozen backend.

\paragraph{Hidden-state alignment}
Mixing preserves the target timeline, allowing framewise supervision from clean speech. We align the conditioned student states at L12 and L18 with teacher states at the same depths, and also align the final layer-normalized encoder outputs, denoted L24. Let \(h^\theta_{t,l}\) and \(h^0_{t,l}\) be student and teacher states at frame \(t\) and supervision point \(l\in\{12,18,24\}\). For either path, \(\tilde{h}_{t,l}=(h_{t,l}-\mu_D(h_{t,l}))/\sqrt{\sigma_D^2(h_{t,l})+\epsilon}\) normalizes each frame over its \(D\) features, where \(\mu_D\) and \(\sigma_D^2\) are the feature mean and variance and \(\epsilon=10^{-5}\). This reduces sensitivity to absolute state scale. With \(m_t\in\{0,1\}\) marking frames valid in both paths, the alignment loss is
\begin{equation}
\mathcal{L}^{l}_{\mathrm{norm}}
=
\frac{1}{\sum_t m_t}
\sum_t m_t
\frac{\left\|\tilde{h}^{\,\theta}_{t,l}
-\tilde{h}^{\,0}_{t,l}\right\|_2^2}{D}.
\end{equation}
We combine the three layer losses as
\begin{equation}
\mathcal{L}_{\mathrm{rep}}
=
0.10\mathcal{L}^{12}_{\mathrm{norm}}
+0.40\mathcal{L}^{18}_{\mathrm{norm}}
+0.50\mathcal{L}^{24}_{\mathrm{norm}}.
\end{equation}
L12 supplies an intermediate constraint, while the larger L18/L24 weights emphasize states closer to the encoder output and frozen backend.

\paragraph{Language-aware supervision}
Target-transcript cross-entropy (CE) directly supervises word recovery, while knowledge distillation (KD) matches the teacher's token distributions. Let \(Y=(y_1,\ldots,y_{|Y|})\) be the target transcript. Both paths use teacher forcing with the ASR instruction \(q_{\mathrm{asr}}\) and preceding ground-truth tokens \(y_{<i}\). For the student distribution \(p_\theta\), CE is
\begin{equation}
\mathcal{L}_{\mathrm{ce}}
=
-\frac{1}{|Y|}
\sum_{i=1}^{|Y|} \log p_\theta(y_i \mid y_{<i}, x_{\mathrm{mix}}, r, q_{\mathrm{asr}}).
\end{equation}
Let \(z_i^0\) and \(z_i^\theta\) be the teacher and student logits at output position \(i\). Their softened distributions are \(\pi_i^0=\mathrm{softmax}(z_i^0/T)\) and \(\pi_i^\theta=\mathrm{softmax}(z_i^\theta/T)\). KD minimizes their Kullback--Leibler (KL) divergence:
\begin{equation}
\mathcal{L}_{\mathrm{kd}}
=
\frac{T^2}{|Y|}
\sum_{i=1}^{|Y|}
\mathrm{KL}\left(\pi_i^0 \,\|\, \pi_i^\theta\right),
\end{equation}
where \(T=2\) is the distillation temperature and the divergence is evaluated only on supervised output tokens. With scalar weights \(\lambda_{\mathrm{ce}}\) and \(\lambda_{\mathrm{kd}}\), the mixture-branch loss is
\begin{equation}
\mathcal{L}_{\mathrm{mix}}
=
\mathcal{L}_{\mathrm{rep}}
+\lambda_{\mathrm{ce}}\mathcal{L}_{\mathrm{ce}}
+\lambda_{\mathrm{kd}}\mathcal{L}_{\mathrm{kd}}.
\end{equation}

\paragraph{Standard-ASR preservation}
To retain recognition on non-overlapped speech, the same TS-Encoder also processes \(x_{\mathrm{tar}}\) with an independent same-speaker reference. We align its states and token distributions with those of the clean-target teacher using the same hidden-state alignment and KD, denoted \(\mathcal{L}_{\mathrm{single\mbox{-}rep}}\) and \(\mathcal{L}_{\mathrm{single\mbox{-}kd}}\). Transcript CE remains on the mixture path, where target-word recovery requires speaker selection.

\paragraph{Overall objective}
With scalar weights \(\lambda_{\mathrm{single\mbox{-}kd}}\) and \(\alpha_{\mathrm{single}}\), the auxiliary and total objectives are
\begin{equation}
\begin{aligned}
\mathcal{L}_{\mathrm{single}}
&=
\mathcal{L}_{\mathrm{single\mbox{-}rep}}
+
\lambda_{\mathrm{single\mbox{-}kd}}
\mathcal{L}_{\mathrm{single\mbox{-}kd}},\\
\mathcal{L}
&=
\mathcal{L}_{\mathrm{mix}}
+
\alpha_{\mathrm{single}}\mathcal{L}_{\mathrm{single}}.
\end{aligned}
\end{equation}
The first stage learns target recovery by optimizing \(\mathcal{L}_{\mathrm{mix}}\) alone (\(\alpha_{\mathrm{single}}=0\)). The second stage retains this mixture objective and adds single-speaker preservation with \(\alpha_{\mathrm{single}}=0.20\). We use \(\lambda_{\mathrm{ce}}=0.05\), \(\lambda_{\mathrm{kd}}=0.20\), and \(\lambda_{\mathrm{single\mbox{-}kd}}=0.20\).

\subsection{Inference}
At inference, \(H_\theta\) encodes the mixture and reference, and \(P_0\) and \(B_0\) process its output with the task instruction. The backend either transcribes the target speech or answers using the speech representations and a written passage or question. Direct speech QA uses the same encoder without QA training or an intermediate transcript. The clean-target teacher is used only during training.

\begin{figure*}[t]
\centering
\includegraphics[width=.96\textwidth]{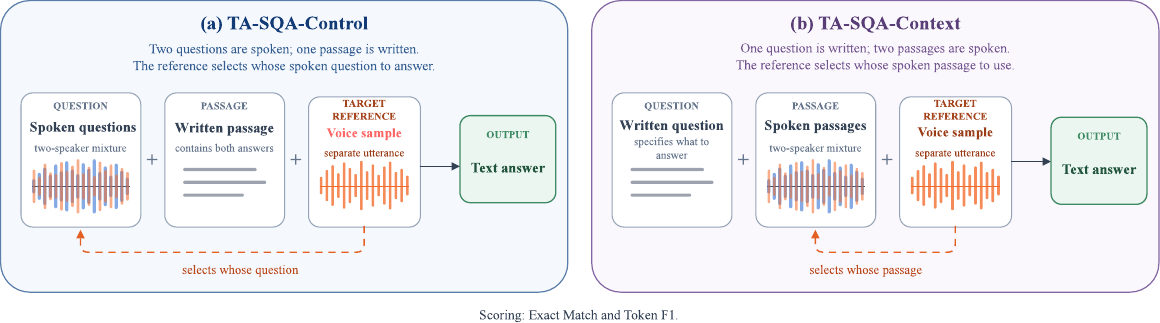}
\caption{TA-SQA evaluation settings. Control answers the referenced speaker's question using a written passage that supports both questions; Context answers a written question using the passage spoken by the referenced speaker.}
\label{fig:ta-sqa-benchmark}
\end{figure*}

\section{Benchmark}
Target-speaker ASR tests whether a model recovers the referenced speaker's words, but cannot show whether that content supports language understanding. We therefore introduce TA-SQA, a controlled evaluation based on SQuAD \cite{rajpurkar2016squad}. Its two settings place speaker ambiguity in either the spoken question or spoken passage (Figure~\ref{fig:ta-sqa-benchmark}).

\subsection{Benchmark Design}
Each example contains a written passage or question, a two-speaker mixture, and a separate reference utterance. The written input supplies the passage or question, the mixture carries competing content, and the reference identifies the target speaker. The model returns a short text answer scored against the SQuAD gold answers associated with the referenced speaker's question or passage. Reusing each mixture for both target speakers limits acoustic variation between the paired examples.

\subsection{TA-SQA-Control}
TA-SQA-Control evaluates whether the model can understand and answer the question spoken by the referenced speaker. Two speakers ask different questions that can both be answered from the same written passage. The paired examples keep the passage and spoken-question mixture fixed, while the reference and corresponding gold answer change with the target speaker. This setting directly tests whether reference identity determines which spoken question is answered. The test split contains 3000 mixtures and 6000 examples.

\subsection{TA-SQA-Context}
TA-SQA-Context evaluates whether the model can use the passage spoken by the referenced speaker to answer a written question. The mixture contains two paragraph-length passages from different paragraphs of the same SQuAD article. Across the paired examples, the mixture stays fixed, while the written question, matching reference, and gold answer change together with the target speaker. Compared with Control, this setting requires retaining answer-relevant evidence across longer speech.

To keep the alternatives distinguishable, paragraphs and questions are not reused; neither passage contains the other's annotated gold answers; and the two answers cannot be identical, substrings of one another, or highly overlapping in tokens. At least 80\% of the duration of the target sentence containing the gold answer overlaps active speech from the competing speaker. The test split contains 800 mixtures and 1600 examples.

\subsection{Construction and Scoring}
Both settings retain the original passages, questions, and alternative human-annotated gold answers (gold aliases) from the SQuAD v1.1 validation set. Control uses an article-disjoint 200-mixture development split and 3000-mixture test split. Spoken content is synthesized with Kokoro-82M v1.0 \cite{kokoro2025kokoro82m} using 20 fixed American English voices, with same-gender and different-gender pairs balanced in each setting. Within each pair, the references share neutral text and differ only in speaker voice; these texts are independent of SQuAD and checked against the gold aliases.

All audio is 16 kHz mono. The two utterances start together without trimming or time stretching. We mix them at a 0~dB active-speech signal-to-interference ratio (SIR) so that neither speaker is consistently louder. A fixed parser applies SQuAD normalization and scores the best gold alias: exact match (EM) requires an exact normalized answer, while Token F1 is the harmonic mean of token precision and recall.

\section{Experiments}
We evaluate whether TS-Encoder helps a Speech LLM follow and understand a target speaker in overlapping speech. On Libri2Mix, we test whether the reference guides speaker selection and whether single-speaker ASR accuracy is preserved. REAL-T tests generalization to natural conversations, while TA-SQA tests whether speaker selection extends to spoken language understanding. We also evaluate reference conditioning, training objectives, and inference cost.

\subsection{Data and Evaluation Tasks}
\paragraph{Recognition and reference control}
The 16-kHz, max-length Libri2Mix test set \cite{cosentino2020librimix} contains 3000 two-speaker mixtures with no added noise. Evaluating each speaker as the target yields 6000 trials. The 5th and 95th percentiles of the SIR measured over the full mixture are \(-7.4\) and \(+7.4\)~dB, respectively. Each reference is a fixed segment from a different utterance of the target speaker. Reference durations range from 1.29 to 5.00 s (mean 3.64 s, median 3.61 s). For single-speaker ASR, we replace the mixture with the clean target utterance and retain the same reference. For extraction cascades, the clean speech still passes through the extractor.

We keep the mixture fixed and switch the reference to test whether the model follows the designated speaker rather than the louder one. We score each output against both source transcripts. For each transcript, we divide the word edit distance by its own word count. An output favors the target if its word error rate (WER) is lower against the target transcript. Bidirectional success requires this for both references. To test whether selection requires shared words, we examine trials in which the transcript of the full reference utterance shares no words with the target transcript after normalization. We also test the input itself as the reference.

\paragraph{Real conversational speech}
We test generalization beyond simulated mixtures on REAL-T English PRIMARY \cite{li2025realt}. Its 320 segments of up to 30 s come from meetings (AMI) and dinner conversations (CHiME6 and DiPCo). Each has two to four speakers, typically three or four. Relative speech levels vary naturally, and speech overlap averages 50\% across segments. The target is the speaker with the largest share of speaking time in each segment. Pairing segments with separate enrollment utterances yields 1270 trials: 592 from AMI, 545 from CHiME6, and 133 from DiPCo. We use the same text normalization for all systems and average WER over trials. Libri2Mix uses corpus WER: total word edits divided by total reference words.

\paragraph{Spoken question answering}
Direct speech QA uses the mixture and reference with a written passage (Control) or question (Context). In Control, we switch the reference while keeping the mixture and passage fixed. We test whether each response in a pair scores higher in Token F1 against its intended answer than against the alternative. We also measure how often both responses in a pair are exactly correct and how often an individual response exactly matches an accepted answer to the other speaker's question. In Context, the written question and reference change together.

As clean-input controls, we give unmodified MiniCPM either the clean target speech or its transcript, along with the written input and no speaker reference. For text QA on Control, each recognizer transcribes the target question from the mixture and reference alone. The same frozen MiniCPM text backend then receives only the predicted question and the original passage in a new request.

\subsection{Compared Systems}
\paragraph{Speech LLM and waveform-extraction systems}
Unmodified MiniCPM-o 4.5 \cite{cui2026minicpmo45} receives no speaker reference. WeSep-BSRNN first extracts the target waveform with a Libri2Mix-trained band-split recurrent neural network from WeSep \cite{wang2024wesep} and passes it to MiniCPM. WeSep-BSRNN + FT adds full fine-tuning (FT) of the Whisper encoder to test whether the cascade benefits from adapting the recognizer. The frozen extractor still selects the speaker. We train jointly on mixtures and single-speaker speech for three epochs with hidden-state alignment, transcript cross-entropy, and output distillation. We use a global batch size of 48 and a learning rate of \(10^{-6}\), selecting the checkpoint by development loss. TS-Encoder instead replaces MiniCPM's audio encoder with our reference-conditioned encoder. In both training settings, the teacher, projector, pooler, and language backend remain frozen.

\paragraph{Target-speaker ASR baselines}
We compare SQ-Whisper \cite{guo2025sqwhisper}, Whisper-Sidecar \cite{meng2024whispersidecar}, and Persona-ASR \cite{meiramov2026personaasr}, which transcribe the target directly without waveform extraction. SQ-Whisper and Whisper-Sidecar use Whisper-medium with reproduced checkpoints trained from their released implementations on Libri2Mix train-100 and train-100 plus train-360, respectively. SQ-Whisper averages the five checkpoints with the best development accuracy; Whisper-Sidecar uses a development-selected checkpoint. Persona-ASR uses its public WavLM-based recognition backbone, an ECAPA speaker encoder, and English connectionist temporal classification (CTC) decoding, without target-absence filtering. Its published training data combine English Libri3Mix and Kazakh mixtures. These systems supply transcripts for REAL-T and predicted questions for Control text QA. On REAL-T, we also evaluate four waveform extractors with Whisper-large-v2, using each extractor's best reported configuration for English PRIMARY \cite{li2025realt}. Both BSRNN and BSRNN-HR use VoxCeleb1-trained weights.

\subsection{Training and Inference}
\paragraph{TS-Encoder training}
The full model trains 336.6M parameters: the 307.2M Whisper encoder \cite{radford2023whisper} and 29.4M conditioning parameters. Training uses Libri2Mix train-460, with 129,400 target-speaker training examples and 6000 development examples, for ten mixture-only epochs followed by three epochs with the single-speaker preservation objective. AdamW uses encoder/conditioning learning rates of \(10^{-6}/10^{-4}\), no weight decay, and gradient clipping at 1.0. The global batch size is 24 on four H100 GPUs, with BF16 computation and seed 1234. Development selection minimizes hidden-state alignment plus \(0.05\) times transcript cross-entropy; output distillation is included in the training objective. Clean target speech supplies training supervision only.

\paragraph{Component comparisons}
We compare models trained with and without hidden-state alignment for ten mixture-only epochs, retaining transcript cross-entropy and output distillation. The ungated variant adds the projected cross-attention output directly to the mixture states and retains the full two-stage schedule. To separate the effect of single-speaker supervision from that of longer training, we continue from the same first-stage model for three epochs with or without the single-speaker objective. To assess whether the order of training matters, we also optimize both objectives jointly from initialization.

\paragraph{Reference conditioning depth}
To test whether a single reference update suffices, we retain just one gated update after the convolutional front end, L6, or L12. At L12, we apply the update before computing the first alignment loss. In all three variants, we train the entire encoder for ten epochs on train-460 with \(\mathcal{L}_{\mathrm{mix}}\) and alignment at L12, L18, and the encoder output. The global batch size is 24 except for the front-end variant and the first four epochs of the L6 variant, which use 8. We measure target WER on all 6000 Libri2Mix test trials after the first stage and break the word errors down into substitutions, deletions, and insertions.

\paragraph{Decoding and scoring}
Generation is deterministic and batch size is one. The main MiniCPM ASR comparisons use three-beam decoding with a 96-token limit. QA generation is limited to 32 tokens. Direct TS-Encoder QA uses greedy decoding; both WeSep-BSRNN variants use MiniCPM's official chat interface with three-beam decoding on Control and Context. The clean-input controls use three beams on Control and greedy decoding on Context. All transcription-to-QA routes share the text-QA prompt and three-beam decoding. SQ-Whisper uses beam size one, Whisper-Sidecar uses its target-talker selector and deterministic generation, and Persona-ASR uses greedy CTC decoding. Generated text is truncated at the first speech-end marker, when present, before normalization and scoring. Empty predictions remain in the evaluation.

On Control, we compute corpus WER from one set of question transcripts per recognizer against 62,419 reference words. For the three external text-QA baselines, EM and Token F1 are means over three runs with fixed checkpoints, inputs, and scoring. Paired confidence intervals (CIs) use 50,000 cluster-bootstrap resamples with seed 20260728, clustering by physical mixture for ASR and by paired example for QA. They quantify test-item sampling uncertainty for the corresponding outputs.

\paragraph{Computation}
Measurements use a single H100 80GB, batch size one, independent warm-up, and three timed repetitions. The ASR comparison samples 120 Libri2Mix mixtures across four duration strata and fixes greedy decoding for TS-Encoder and WeSep-BSRNN without encoder fine-tuning. The speech front end comprises reference-conditioned encoding for TS-Encoder, or waveform extraction followed by Whisper encoding for WeSep-BSRNN; complete ASR additionally includes language generation. The QA comparison uses 64 Control trials and retains each route's decoding configuration above. Reference processing is repeated for every request. CUDA-synchronized timing includes feature preparation and device transfer, but excludes model loading, disk reads, and logging; per-trial medians across repetitions are aggregated. Real-time factor (RTF) is total processing time divided by total mixture duration. Major-operator estimates cover linear, convolutional, recurrent, and attention matrix operations, counting one multiply--accumulate (MAC) as two floating-point operations (FLOPs). Other operations, such as normalization, softmax, and feature transforms, contribute to measured time but are not included in the FLOP estimate.

\section{Results}
\label{sec:results}
TS-Encoder learns to follow a designated speaker in overlapping speech while largely preserving single-speaker recognition. The resulting speech representations let the frozen language backend understand what that speaker says without first generating a transcript.

\subsection{Target-Speaker Recognition and Reference Control}
On Libri2Mix, TS-Encoder achieves a target WER of 10.67\% without reconstructing the target waveform (Table~\ref{tab:asr-clean}), a reduction of 1.87 percentage points relative to the WeSep-BSRNN cascade (95\% CI: 0.98--2.77). Its single-speaker WER is 2.72\%, just 0.42 points above that of unmodified MiniCPM. Even when the cascade's Whisper encoder is fully fine-tuned, TS-Encoder's WER remains lower by 1.33 percentage points on mixtures and 1.66 points on single-speaker inputs.

\begin{table}[!ht]
\centering
\renewcommand{\arraystretch}{1.15}
\caption{ASR on Libri2Mix With MiniCPM-o 4.5. FT updates only the Whisper encoder}
\label{tab:asr-clean}
\begin{tabular*}{\columnwidth}{@{\extracolsep{\fill}}lcc@{}}
\toprule
\makebox[9.5em][l]{\raisebox{0.55em}{System}} & \shortstack{\makebox[7.5em]{Target-speaker}\\WER (\%) $\downarrow$} & \shortstack{\makebox[7.5em]{Single-speaker}\\WER (\%) $\downarrow$} \\
\midrule
MiniCPM-o 4.5 & 70.55 & \textbf{2.30} \\
WeSep-BSRNN & 12.53 & 7.71 \\
WeSep-BSRNN + FT & 12.00 & 4.38 \\
TS-Encoder & \textbf{10.67} & 2.72 \\
\bottomrule
\end{tabular*}
\end{table}

With the mixture held fixed, switching the reference lets us distinguish target selection from a consistent preference for one voice. In 91.90\% of mixtures (95\% CI: 90.90--92.87\%), each of the two transcripts is closer to the words of the speaker specified by its reference. Across individual trials, 95.92\% of outputs favor the target transcript (95\% CI: 95.42--96.40\%). The proportion is 94.35\% even in the 1328 trials where the reference and target utterances share no words. The reference can thus identify whose speech to transcribe without supplying any of the target words.

By contrast, using the input itself as the reference gives 2.24\% WER for a single speaker but 65.03\% for a mixture, where both voices are present and neither is identified as the target.

\subsection{Recognition in Real Conversations}
In meetings and dinner conversations, the target may pause for a reply, interrupt another speaker, or resume speaking after several turns. REAL-T tests whether speaker selection learned from simulated mixtures of read speech transfers to these changing patterns of overlap in noisy, reverberant rooms.

\begin{table}[!ht]
\centering
\renewcommand{\arraystretch}{1.15}
\caption{Target-Speaker ASR on REAL-T English PRIMARY. Mean WER over 1270 trials can exceed 100\% due to insertions}
\label{tab:realt}
\begin{tabular*}{0.82\columnwidth}{@{\extracolsep{\fill}}lc@{}}
\toprule
System & \makebox[8.5em]{WER (\%) $\downarrow$} \\
\midrule
\multicolumn{2}{@{}l}{\textit{TSE + Whisper-large-v2 \cite{li2025realt}}} \\
TSELM-L & 192.39 \\
USEF-TFGridNet & 87.27 \\
BSRNN & 69.63 \\
BSRNN-HR & 66.46 \\
\midrule
\multicolumn{2}{@{}l}{\textit{Target-speaker ASR}} \\
SQ-Whisper & 105.90 \\
Whisper-Sidecar & 134.54 \\
Persona-ASR & 98.58 \\
\midrule
\multicolumn{2}{@{}l}{\textit{Speech LLM}} \\
TS-Encoder & \textbf{65.36} \\
\bottomrule
\end{tabular*}
\end{table}

Without adaptation to REAL-T, TS-Encoder achieves the lowest mean WER on English PRIMARY among the systems in Table~\ref{tab:realt} (65.36\%). It outperforms all three target-speaker recognizers and lowers WER by 1.10 percentage points relative to the strongest extraction cascade, BSRNN-HR with Whisper-large-v2 (66.46\%). The advantage of selecting the target during encoding thus extends to spontaneous conversation, where speakers take turns as well as talk over one another.

\subsection{Transfer to Spoken Question Answering}
TS-Encoder outperforms both WeSep-BSRNN variants in EM and Token F1 on Control and Context without QA-specific adaptation (Table~\ref{tab:qa-main}). Its EM advantage over WeSep-BSRNN + FT is 10.67 percentage points on Control (95\% CI: 9.63--11.70) and 3.69 points on Context (95\% CI: 1.75--5.63).

\paragraph{Selecting the spoken question}
A correct answer on a single trial could come from always following the more prominent voice. Control distinguishes this behavior from following the reference. The two questions in each mixture have distinct answers in the same written passage. We keep the mixture and passage fixed and change only the voice reading the neutral reference text. To answer both questions correctly, the model must switch which speaker it follows.

TS-Encoder produces exact matches for both answers in 50.23\% of the 3000 pairs, compared with 37.17\% for WeSep-BSRNN + FT and 38.27\% for WeSep-BSRNN. In 84.40\% of pairs, both TS-Encoder responses score higher in Token F1 against their intended answers than against the alternatives. Only 0.88\% of individual responses exactly match the other speaker's answer, versus 3.40\% for the fine-tuned cascade. The reference thus guides whose question the model answers as well as whose words it transcribes.

\begin{table}[!ht]
\centering
\renewcommand{\arraystretch}{1.15}
\caption{Direct Speech QA on TA-SQA With MiniCPM-o 4.5. Bold marks the best result among mixture inputs}
\label{tab:qa-main}
\begin{tabular*}{\columnwidth}{@{\extracolsep{\fill}}lcccc@{}}
\toprule
\multirow{2}{*}[-0.7ex]{System / input} & \multicolumn{2}{c}{Control (\%) $\uparrow$} & \multicolumn{2}{c}{Context (\%) $\uparrow$} \\
\cmidrule(lr){2-3}\cmidrule(l){4-5}
& \makebox[4em]{EM} & \makebox[4em]{Token F1} & \makebox[4em]{EM} & \makebox[4em]{Token F1} \\
\midrule
\multicolumn{5}{@{}l}{\textit{Clean inputs}} \\
Ground-truth text & 82.68 & 90.96 & 77.50 & 88.76 \\
Clean target speech & 74.55 & 86.08 & 59.00 & 74.19 \\
\midrule
\multicolumn{5}{@{}l}{\textit{Mixture inputs}} \\
WeSep-BSRNN & 60.60 & 73.13 & 53.25 & 69.51 \\
WeSep-BSRNN + FT & 59.42 & 72.31 & 53.06 & 68.48 \\
TS-Encoder & \textbf{70.08} & \textbf{81.96} & \textbf{56.75} & \textbf{72.24} \\
\bottomrule
\end{tabular*}
\end{table}

\paragraph{Finding evidence in spoken passages}
In Context, the written question specifies what to look for and the reference identifies whose passage to follow. Here the answer itself must be recovered from the overlapping speech. TS-Encoder reaches 56.75\% EM, within 2.25 points of unmodified MiniCPM given the clean target passage. The same frozen backend can thus use the encoded speech to locate evidence in a longer passage as well as to interpret a short question.

\paragraph{Transcription followed by text QA}
With a shared text-QA backend, TS-Encoder yields the lowest question WER (9.95\%) and the highest EM and Token F1 on Control (Table~\ref{tab:qa-text}). It leads SQ-Whisper, the strongest external system on QA, by 4.25 EM and 3.12 Token F1 points. With the passage and backend fixed, these gains suggest that TS-Encoder better preserves the details needed to answer the question.

\begin{table}[!ht]
\centering
\renewcommand{\arraystretch}{1.15}
\caption{TA-SQA-Control With MiniCPM. WER, EM, and Token F1 cover 6000 trials. Compute is the estimated cost of major operations per trial, averaged over 64 trials}
\label{tab:qa-text}
\setlength{\tabcolsep}{4pt}
\begin{tabular*}{\columnwidth}{@{\extracolsep{\fill}}lcccc@{}}
\toprule
\raisebox{0.55em}{System} & \shortstack{Question\\WER (\%) $\downarrow$} & \shortstack{EM\\(\%) $\uparrow$} & \shortstack{Token F1\\(\%) $\uparrow$} & \shortstack{Compute\\(TFLOPs) $\downarrow$} \\
\midrule
\multicolumn{5}{@{}l}{\textit{ASR $\rightarrow$ Text QA}} \\
SQ-Whisper & 18.84 & 72.80 & 82.45 & 11.14 \\
Whisper-Sidecar & 15.49 & 71.02 & 80.73 & 12.60 \\
Persona-ASR & 28.41 & 68.28 & 77.85 & 10.42 \\
TS-Encoder & \textbf{9.95} & \textbf{77.05} & \textbf{85.57} & 14.76 \\
\midrule
\multicolumn{5}{@{}l}{\textit{Direct speech QA}} \\
TS-Encoder & -- & 70.08 & 81.96 & 4.38 \\
\bottomrule
\end{tabular*}
\end{table}

For TS-Encoder, transcribing first raises EM from 70.08\% to 77.05\% (a gain of 6.97 points; 95\% CI: 5.87--8.07). This route presents the question and passage to the backend as text. In direct QA, the frozen backend instead interprets the target speech alongside the written passage. The representations learned for transcription therefore also support answering without an intermediate transcript.

\subsection{Component and Training Analysis}
\paragraph{Learning target representations}
Transcript cross-entropy and output distillation constrain what the frozen backend predicts. Hidden-state alignment also guides what it receives, using the original encoder's representation of the same utterance in isolation. Adding alignment to the two output losses lowers target WER from 17.48\% to 11.64\% (Table~\ref{tab:ablation}). Single-speaker WER also falls from 9.21\% to 4.34\%, before the second stage introduces the single-speaker objective. Since this test has no competing voice to suppress, the gain suggests that alignment also helps preserve the form of speech representation the frozen backend was trained to interpret.

\begin{table}[!ht]
\centering
\renewcommand{\arraystretch}{1.15}
\caption{TS-Encoder Ablations on Libri2Mix. Alignment variants use ten mixture-training epochs; gating variants use both stages}
\label{tab:ablation}
\begin{tabular*}{\columnwidth}{@{\extracolsep{\fill}}lcc@{}}
\toprule
\makebox[9.5em][l]{\raisebox{0.55em}{Configuration}} & \shortstack{\makebox[7.5em]{Target-speaker}\\WER (\%) $\downarrow$} & \shortstack{\makebox[7.5em]{Single-speaker}\\WER (\%) $\downarrow$} \\
\midrule
\multicolumn{3}{@{}l}{\textit{Hidden-state alignment}} \\
Without alignment & 17.48 & 9.21 \\
With alignment & \textbf{11.64} & \textbf{4.34} \\
\midrule
\multicolumn{3}{@{}l}{\textit{Reference gate}} \\
Ungated & 11.55 & 2.74 \\
Gated & \textbf{10.67} & \textbf{2.72} \\
\bottomrule
\end{tabular*}
\end{table}

\paragraph{Multi-depth reference conditioning}
A single reference update after the front end or at L6 gives similar target WERs (16.14\% and 15.96\%, respectively; Table~\ref{tab:single-point}). Waiting until L12 yields 25.64\% WER, with most of the additional errors coming from insertions. Until the first update, the encoder produces identical mixture states for either target. Early conditioning lets the encoder use voice identity while it is still processing local acoustic cues.

\begin{table}[!ht]
\centering
\renewcommand{\arraystretch}{1.15}
\caption{First-Stage Target ASR on Libri2Mix. The multi-depth result comes from the alignment comparison}
\label{tab:single-point}
\begin{tabular*}{0.82\columnwidth}{@{\extracolsep{\fill}}lc@{}}
\toprule
Conditioning position & \makebox[8.5em]{Target WER (\%) $\downarrow$} \\
\midrule
Front end only & 16.14 \\
L6 only & 15.96 \\
L12 only & 25.64 \\
\midrule
Multi-depth (Table~\ref{tab:ablation}) & 11.64 \\
\bottomrule
\end{tabular*}
\end{table}

Neither early update alone matches the multi-depth model (11.64\% WER). After a single update, the mixture states are the only source of target identity for deeper layers. Repeated updates let them consult the reference again as they form representations of words in context. The results favor introducing speaker identity early and revisiting it as the mixture representation evolves.

\paragraph{Reference gating}
Cross-attention retrieves relevant information from the reference. The gate controls how much of that information to add to each mixture state. Without the gate, cross-attention alone already yields 11.55\% target WER. Gating lowers it by a further 0.88 percentage points to 10.67\%, with little change in single-speaker WER (2.74\% to 2.72\%).

\paragraph{Preserving single-speaker recognition}
Starting from the same first-stage model, three more epochs on mixtures alone give 4.74\% single-speaker WER. Including the preservation objective over the same three epochs reduces it to 2.72\%, while target WER also falls from 10.97\% to 10.67\%. The 2.02-point gain in single-speaker recognition therefore reflects the added supervision rather than longer training alone. Joint training from initialization yields a similar balance between target and single-speaker recognition (10.79\% and 2.85\% WER, respectively).

\subsection{Computational Efficiency}
TS-Encoder recomputes the reference states and applies all four conditioning blocks on every request. Including these operations, target selection and encoding cost 198.34 GMACs per trial, compared with 502.05 GMACs for waveform extraction followed by Whisper encoding in WeSep-BSRNN (Table~\ref{tab:cost}). On the same H100 and Libri2Mix inputs, mean speech-front-end latency falls from 178.24 to 32.95 ms.

\begin{table}[!ht]
\centering
\renewcommand{\arraystretch}{1.15}
\caption{Libri2Mix ASR Cost on One H100 With Greedy Decoding. Front-end costs include encoding, reference processing, and extraction when used}
\label{tab:cost}
\setlength{\tabcolsep}{4pt}
\begin{tabular*}{\columnwidth}{@{\extracolsep{\fill}}lcccc@{}}
\toprule
\multirow{3}{*}[-0.35ex]{System} & \multicolumn{2}{c}{Speech front end} & \multicolumn{2}{c}{Complete ASR} \\
\cmidrule(lr){2-3}\cmidrule(l){4-5}
& \shortstack{\makebox[5em]{Latency}\\(ms) $\downarrow$} & \shortstack{\makebox[5em]{Compute}\\(GMACs) $\downarrow$} & \shortstack{\makebox[5em]{Latency}\\(ms) $\downarrow$} & \makebox[5em]{\raisebox{0.55em}{RTF $\downarrow$}} \\
\midrule
WeSep-BSRNN & 178.24 & 502.05 & 837.40 & 0.0986 \\
TS-Encoder & 32.95 & 198.34 & 620.79 & 0.0731 \\
\bottomrule
\end{tabular*}
\end{table}

Including language generation, mean ASR latency falls from 837.40 to 620.79 ms (25.9\%). The relative saving is smaller than for the speech front end alone because both systems still generate the transcript with the same language backend.

On Control, the text route calls the language backend twice, first to transcribe the question and then to answer it. Direct QA generates only the answer. Its estimated cost is 4.38 TFLOPs per trial, about 70\% below the 14.76 TFLOPs for transcription followed by text QA with the same encoder (Table~\ref{tab:qa-text}). An explicit transcript yields higher answer accuracy, whereas passing the target speech representations directly to the backend requires less computation.

\FloatBarrier

\section{Conclusion}
When voices overlap, a Speech LLM must use acoustic identity to determine whose words should guide its response. TS-Encoder makes this selection during encoding by consulting the reference utterance at multiple depths. During training, we align mixture hidden states with the original encoder's clean-target states to preserve the target speaker's words in a form the frozen language backend can interpret. Target-speaker recognition transfers from simulated mixtures to real conversations, while single-speaker performance remains close to that of the original model. With the mixture held fixed, switching the reference voice can change whose words the model transcribes and whose question it answers. Speaker selection learned for transcription thus extends to spoken language understanding without QA-specific adaptation or waveform reconstruction.

\bibliographystyle{IEEEtran}
\bibliography{references}

\end{document}